\documentclass[letterpaper]{article} % DO NOT CHANGE THIS
\usepackage{aaai2026}  % DO NOT CHANGE THIS
\usepackage{times}  % DO NOT CHANGE THIS
\usepackage{helvet}  % DO NOT CHANGE THIS
\usepackage{courier}  % DO NOT CHANGE THIS
\usepackage[hyphens]{url}  % DO NOT CHANGE THIS
\usepackage{graphicx} % DO NOT CHANGE THIS
\usepackage{natbib}  % DO NOT CHANGE THIS AND DO NOT ADD ANY OPTIONS TO IT
\usepackage{caption} % DO NOT CHANGE THIS AND DO NOT ADD ANY OPTIONS TO IT
\usepackage{algorithm}
\usepackage{algorithmic}

\usepackage{xcolor} %added

\usepackage{makecell} %added
\usepackage{amsmath} % added
\usepackage{booktabs} %added for nice looking table

\usepackage{newfloat}
\usepackage{listings}
\usepackage{hyperref}
\hypersetup{
    colorlinks=true,
    linkcolor=black,
    citecolor=black,
    urlcolor=blue!60!black}
\usepackage{orcidlink}

\DeclareCaptionStyle{ruled}{labelfont=normalfont,labelsep=colon,strut=off} % DO NOT CHANGE THIS
\floatstyle{ruled}
\newfloat{listing}{tb}{lst}{}
\floatname{listing}{Listing}
\title{Changes in Private Messaging Among Young Ukrainian Instagram Users Following Russia's Full-Scale Invasion of Ukraine}
\author{
    Olya Hakobyan\textsuperscript{1}\,\orcidlink{0000-0002-3828-0533}
    \quad
    Oleksandra Symko\textsuperscript{2}
    \quad
    Nina Ziegenbein\textsuperscript{3}\,\orcidlink{0009-0005-4913-8910}
    \\[4pt]
    Christine Kraus\textsuperscript{1}\,\orcidlink{0000-0001-8751-2399}
    \quad
    Oleksii Ignatenko\textsuperscript{2}\,\orcidlink{0000-0001-8692-2062}
    \quad
    Hanna Drimalla\textsuperscript{1}\,\orcidlink{0000-0003-3783-7237}
}
\affiliations{
    \textsuperscript{1} Center for Cognitive Interaction Technology (CITEC), Bielefeld University \\
    \textsuperscript{2} Ukrainian Catholic University, Lviv, Ukraine\\
    \textsuperscript{3} Department of Public Health, Aarhus University, Aarhus, Denmark\\
    {\small\texttt{\{olya.hakobyan, chkraus, drimalla\}@techfak.de}}\\
    {\small\texttt{\{symko.pn, o.ignatenko\}@ucu.edu.ua, ninaz@ph.au.dk}}}

\nocopyright
\begin{document}
\setcitestyle{numbers,square,comma,sort&compress}
\maketitle

\begin{abstract}
Digital trace research has provided important insights into public discourse during armed conflict, but private interpersonal communication remains underexplored during major societal disruptions. We address this gap using privacy-preserving data donation to analyze four years of longitudinal Instagram data of 21 young Ukrainian Instagram users, covering more than 9000 chats alongside public Instagram activity. Using interrupted time-series analysis, we examine changes in communication intensity, timing and network structure around the full-scale invasion of Ukraine. Messaging activity increased immediately after the invasion, with the magnitude of the change rarely observed during the subsequent years. Changes in public activity were inconclusive and less robust to the observation window under the current data constraints. Beyond communication intensity, the invasion coincided with changes in the communication structure. During the six months after the invasion, the participants showed increasing slopes in nighttime activity and the number of weekly active chats, while their communication became progressively less concentrated in their most active chats. Participant-level analysis pointed to heterogeneity in the behavioral changes, showing that aggregate analysis may mask opposing individual responses. Finally, a post-hoc analysis of WhatsApp data from 29 German participants indicated that some changes around the invasion were not confined to those directly exposed to the conflict, although differences in sampling and platform characteristics limit direct comparisons. These findings extend digital trace research on societal crises from predominantly public reactions to private communication, simultaneously broadening the focus beyond activity volume to how communication is organized across time and the social network. 
\end{abstract}

\section{Introduction}
\begin{figure}[t]
    \vspace{1.0\baselineskip} % push down to align with abstract
    \centering
    \includegraphics[width=0.5\textwidth,keepaspectratio]{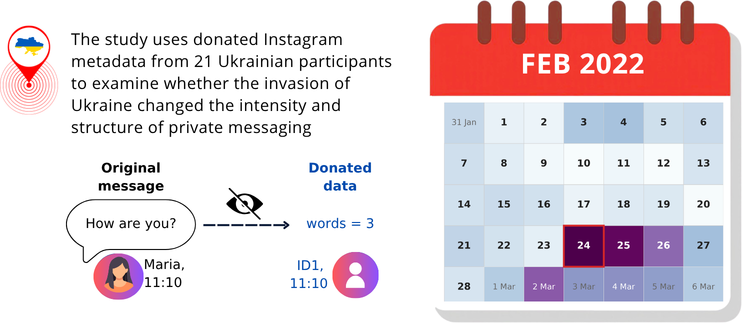}
    \caption{A conceptual overview of the study. Intensity, temporal and structural properties of Instagram activity were analyzed among 21 Ukrainian participants to study the effect of the full-scale Russian invasion on the 24 February 2022. Only fully de-identified data was donated using Dona.}
    \label{fig:concept}
\end{figure}

Periods of war have long been accompanied by extraordinary volumes of interpersonal communication. During World War I, for example, four million letters traveled to or from the front in France every day \cite{Hanna2003}, connecting soldiers with those at home. More broadly, when societal shocks disrupt everyday life, people seek social support known to help with resilience \cite{Townshend2015} as well as provide instrumental \cite{Ginzarly2025} and emotional support \cite{Jurgens2018}. Today, social interactions can occur with unprecedented immediacy through smartphones and social media.  These interactions leave digital traces that researchers have used to study responses to adverse life events and collective disruptions, from personal loss \cite{Hobbs2017,Choi2023} to natural disasters \cite{Moghadas2023,Kryvasheyeu2016,Kim2018}. In the context of armed conflict, existing work has similarly drawn on platforms such as Twitter and Telegram to study public discourse surrounding conflicts such as the full-scale invasion of Ukraine \cite{Gerard2025a, Bawa2025}. Importantly, these lines of work focus heavily on public activity on social media, leaving private chat communication comparatively underexplored. 

The paucity of research on private online communication represents an important gap, as these interactions involve personal ties that people actively maintain outside the public eye, mirroring aspects of their offline social interactions \cite{Croes2021a}. Yet, private communication remains particularly difficult to study at scale as it is inherently inaccessible to outside observation and raises substantial privacy concerns. Recent approaches based on data donation offer a way to overcome this barrier \cite{Hakobyan2025, Boeschoten2020}. By allowing participants to voluntarily share their digital traces in a privacy-preserving manner, data donation makes it possible to study longitudinal patterns of private communication without requiring access to message content. 

This work extends research on online social behavior during crises to include private interpersonal communication alongside public activity. To this end, we focus on the onset of the full-scale Russian invasion of Ukraine. We conducted an online data donation study, in which Ukrainian participants donated  their de-identified Instagram data comprising both public and private activity. In both cases, the donated data does not contain any sensitive personal information but is reduced to pseudonyms, timestamps, reactions, message and post lengths. Hence, our approach provides  longitudinal behavioral traces of public and private communication while minimizing privacy risks. %The Instagram meta-data allows us to characterize how much and when participants communicated, as well as how their communication was distributed across chats. 

The following research questions are addressed: 

\begin{itemize}
    \item \textbf{RQ1}: Did the intensity of online communication change around the onset of the full-scale Russian invasion of Ukraine among Ukrainian participants?

    \item \textbf{RQ2}: Did the temporal and network structure of communication change, i.e., when participants communicated and how communication was distributed across chats?

    \item \textbf{RQ3}: Were behavioral patterns consistent across individuals?
\end{itemize}

We address the research questions by combining Instagram meta-data from 21 Ukrainian participants with interrupted time series, a customary approach for evaluating changes in time-series data following an event \cite{Bernal2017}. We complement this by robustness analyses over an extended observation period of up to four years after the invasion. This allows us to distinguish immediate changes around the onset of the invasion from those observed in longitudinal behavior and to examine variation across participants. Additionally, in a post-hoc analysis, we examine whether the interaction changes observed around the invasion date were also observable in a sample not directly exposed to the armed conflict. This analysis uses WhatsApp data from 29 German participants, obtained using the same data donation platform. 

Our study contributes to computational social science in three ways. First, we extend the study of online social behavior during armed conflict from predominantly public activity to private interpersonal communication, using a privacy-preserving data donation approach suited for vulnerable populations. Second, our findings point to  multidimensional changes in communication behavior during societal disruptions, extending the focus beyond changes in activity volume. Finally, we illustrate the importance of considering individual longitudinal patterns alongside aggregate trends when studying behavioral traces.

\section{Related Work}
\subsection{Research on major life events is limited to public data and shorter time spans}
Major life events often lead to social readjustment, referring to the changes in a person's life and social relationships \cite{Haimson2021}. Following such events, people tend to publicly share their experiences or seek support on social media, with greater social readjustment associated with greater self-reported information sharing \cite{Haimson2021}. Research with public social media data has shown that major life events are reflected in online interaction patterns. For example, major life transitions, such as graduation,  have been shown to reactivate previously dormant social ties \cite{Zhao2025}. Different parts of a social network respond differently to events, such as breakups, job loss or the death of someone close \cite{Choi2023}. \citet{Hobbs2017} showed that the death of a person leads to long-term reorganization of their Facebook network as the interactions among their friends increase and remain elevated even years later. 

Apart from life events affecting individuals, disruptive events affecting entire communities also leave their footprint in digital trace data \cite{Haimson2021}. In collective crises, an increase in communication becomes part of broader processes of community response, social cohesion and resilience \cite{Jurgens2018}. Accordingly, a substantial body of work has used social media data to examine communication during collective disruptions, including natural disasters \cite{Moghadas2023,Kryvasheyeu2016,Kim2018} and terrorist attacks \cite{Garcia2019,Scharwachter2020}. These studies have typically examined changes in the crisis-related activity of affected populations, the content of their posts and the sentiment they express \cite{Moghadas2023,Garcia2019}. From a theoretical perspective, social media activity during disasters is discussed in the light of different phases of disaster response, from the immediate impact phase to subsequent community cohesion and recovery \cite{Ginzarly2025}.

Existing studies on major life events predominantly focus on publicly available data and it remains unclear whether interpersonal communication in private chats also increases in volume and whether it undergoes structural reorganization following disruptive events. In addition, the analysis windows are typically short, extending from a few days to months, limiting the extent to which longer-term communication patterns can be observed.

\subsection{Social media research on the war in Ukraine largely focuses on public discourse}
In the context of the Russian invasion in Ukraine, several Telegram and Twitter datasets have been made available and analyzed. \citet{Bawa2025} investigated pro- and anti-Kremlin Telegram channels in the aftermath of the Russian invasion and found increased engagement in both types of channels with differing narratives. Several papers have performed a more detailed discourse analysis, e.g., examining how specific events, such as the Bucha Massacre, have been portrayed in Ukrainian and Russian Telegram channels \cite{Gerard2025} or how hate speech has evolved parallel to major events in the war \cite{Gerard2025a}. 

Beyond public discourse, research has also examined individuals' experiences of war through social media, such as people's exposure to content depicting violence, death and human suffering through what has been dubbed the “war feed” \cite{Hoskins2023}.  However, social media has also been reported to help people adjust to the new realities, being compared to “survival tools and lifelines”, helping preserve the memory of times before war \cite{Khvorostianov2025}.  Social media platforms, such as TikTok, have given rise to what researchers call “playful trauma”, where users share their experiences as means of coping \cite{Divon2024}. A linguistic analysis of Facebook posts from Ukrainians revealed frequent use of adaptive strategies, such as cognitive reappraisal, when sharing their experiences \cite{Zasiekin2022}. An increased use of Ukrainian relative to Russian has been reported among Ukrainian Twitter users, indicating shifts in the expression of identity following the invasion \cite{Racek2024}.

Taken together, this work provides important insights into what people encounter and express on social media during war. Yet, these studies primarily examine the content people encounter or share publicly, while little is known about how war affects the amount, timing and structure of everyday digital communication.  

\subsection{Behavioral insights can be obtained from minimal messaging data}
Prior to the widespread use of social media data, communication research has harnessed mobile metadata to characterize interpersonal behavior without examining communication content.  Studies using mobile phone records have derived interaction features, such as social signatures and the distribution of communication across an individual's network \cite{Saramaki2014, Alshamsi2016} or reciprocity in dyads \cite{Kovanen2010}. Temporal patterns of communication, such as call times, have been shown to contain sufficient information to derive relationship closeness \cite{Eagle2009}. More recently, metadata-based interaction features have been extended to private messaging data. For instance, communication balance in dyads, interaction distribution between different contacts and temporal burstiness have been shown to reproduce patterns previously documented in the communication literature \cite{Hakobyan2025}. Beyond capturing established communication patterns, such features have also been reported to reveal how communication changes around important life events using messaging metadata.  Participants who were presented with visualizations of their own messaging behavior were often able to relate changes in these patterns to important events in their lives \cite{Hakobyan2025}. At a societal scale, donated WhatsApp data has similarly been used to examine changes around the COVID-19 lockdown, revealing shifts in communication routines and in the types of content exchanged, such as the share of images and videos \cite{Seufert2022}. 

Hence, messaging metadata can provide rich longitudinal insights into interpersonal communication without requiring access to message content. This perspective is particularly important because there is evidence that people may communicate differently in public and private online spaces \cite{Haimson2021}, with private communication more closely reflecting aspects of their offline social interactions \cite{Croes2021a} and focusing on nurturing relationships \cite{Quan-Haase2010}. 

\section{Methodology}
\subsection{Data collection with Dona} 
\begin{figure*}[t]
    \centering
    \includegraphics[width=1\textwidth,keepaspectratio]{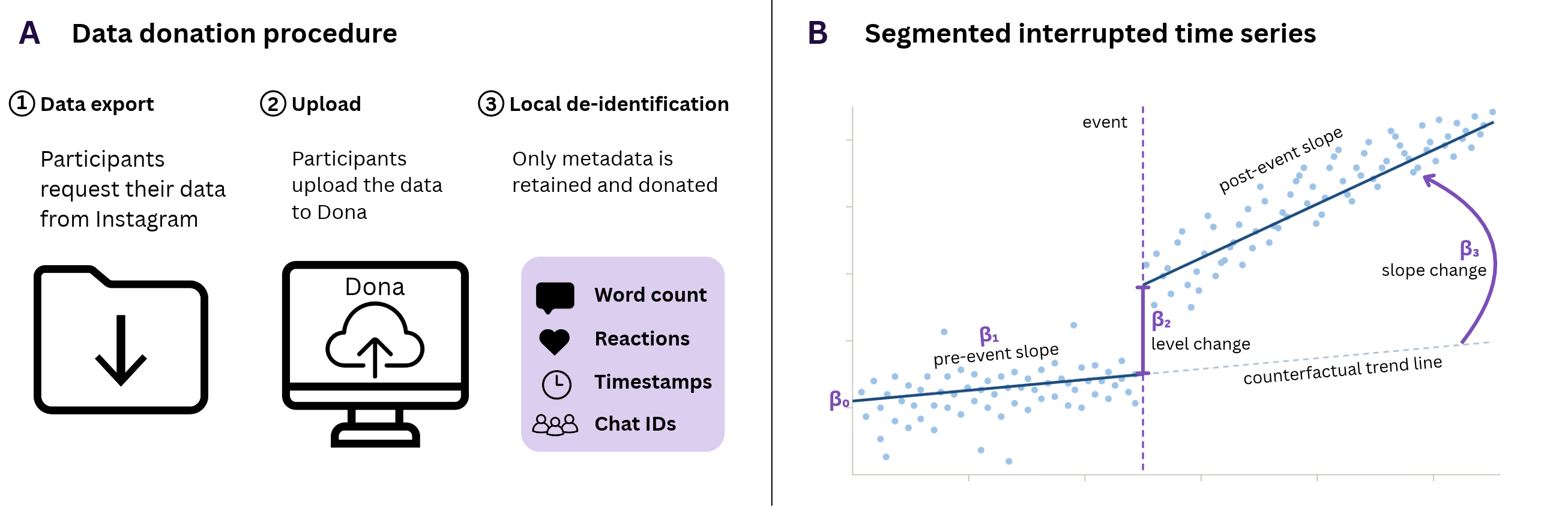}
    \caption{Overview of the data donation process and the ITS analysis. (A) Participants request their data export, upload it to the data donation platform, and the data is locally de-identified in the participant’s browser before donation, submitting only relevant metadata. (B) Schematic illustration of the segmented interrupted time-series analysis. \(\beta_2\) captures the immediate level change at the event, while \(\beta_3\) captures the change in the post-event trend relative to the pre-event trend.}
    \label{fig:methods}
\end{figure*}

\textbf{Online study with Ukrainian sample.} The data in this study was obtained in an online study where participants completed sociodemographic questionnaires and donated their Instagram data. To donate their data, the participants first requested a data export from Instagram and then uploaded the data files to Dona, where the data got de-identified (Figure \ref{fig:methods}A). Importantly, the data was reduced to metadata before donation, meaning that no message content or other private information left the participant's device. Instead, donations were restricted to the length of public or private records (word count of messages, posts and comments; duration of audio messages), timestamps and conversation IDs. The participants could view the de-identified data, ensure that no content was retained and submit the de-identified metadata.

The rigorous approach to data minimization makes Dona particularly suitable for research involving vulnerable populations, as it reduces the privacy risks associated with the content of participants' communication. As this was the first implementation of Dona in Ukraine, participants were recruited through personal referrals to facilitate trust and help participants navigate the technical aspects of the platform. The recruitment took place in January and February of 2026. Participants did not receive financial compensation for their participation. As an acknowledgment for their efforts, they received personalized visualizations of their messaging behavior, including when they were most active on Instagram, in which chats they wrote the most and what their typical response times were.  

\textbf{Post-hoc analysis with German sample.} In a post-hoc analysis, we drew on data from a German sample that donated their data through the same data donation platform as part of a separate study. Similar to the Ukrainian sample, this data was donated early in 2026. Unlike the Ukrainian sample, however, the German sample donated WhatsApp text messaging data with their five closest contacts. The German sample serves as a contextual reference rather than a control group, allowing us to assess whether similar temporal changes were detectable in a population not directly exposed to the conflict.

\textbf{Ethical aspects}. The study was conducted in accordance with the General Data Protection Regulation (GDPR) \cite{GDPR2018}, the European Union's legal framework governing the processing and protection of personal data. Personal data required for study administration, such as email addresses used for communication, were stored separately from the donated data on a university server and not linked to participants' donations. Importantly, the data donation platform allows for explicit consent before submitting the de-identified data to the researchers. The data donation platform received ethical approval under application Nr. EUB-2022-194, and its use with the Ukrainian sample was separately approved under application Nr. EUB-2024-024.  For more information on Dona and procedures, we refer the reader to the original publication \cite{Hakobyan2025}.

\subsection{Data pre-processing}
Instagram generates data exports with timestamps in Coordinated Universal Time (UTC). To align the data with the local Ukrainian time, all timestamps were converted to Kyiv time. This conversion accounted for the twice-yearly daylight saving time shifts, during which the UTC offset changes between UTC+2 in winter and UTC+3 in summer. In German WhatsApp exported data, the local time was encoded instead of UTC. Two timestamps with dates erroneously encoded in the future were identified and removed.

Duplicate donations and one-sided chats, i.e., chats with fewer than two senders, were excluded. To ensure sufficient pre-event messaging activity, we retained donations with at least 10 messages sent by the participant in each of the six months immediately preceding 24 February 2022.  This threshold was defined empirically by comparing thresholds of 10, 25 and 50 messages. We selected the threshold of 10 as higher thresholds produced little additional attrition.

\subsection{Social interaction features}
Using the de-identified data, we constructed social interaction features describing the intensity, temporal patterns and the network properties of participants' activity. Data was aggregated into Thursday--Wednesday weeks, aligning the start of the first post-event week with the invasion date. We chose a weekly time scale because it reduces the variability observed at the daily level while retaining greater temporal resolution than monthly aggregation. Hence, features relying on counts were summed, averages and proportions calculated weekly. While many features can be derived from communication data, we focused on interpretable and relatively straightforward measures, as more complex features may capture behavior at different temporal scales \cite{Krings2012,Saramaki2015} and complicate a common analytical framework for the purposes of the current analysis.

\textbf{Intensity} features capture the volume of public activities and private messages. For public activities, counts of reactions, public posts and comments were included. For private communication, the numbers of sent text and audio messages were assessed.  To capture relationships among the measures of activity intensity, we also calculated the number of words per message and the proportion of private communication relative to total recorded activity.

\textbf{Temporal features} comprised the number of active hours per week, defined as an hour interval containing at least one recorded activity (e.g., sent messages, reactions). In addition, the proportion of activity occurring at night was calculated, defined as the activity between 00:00 and 05:00. 

\textbf{Network features} measured the number of active chats, defined as a chat containing at least one text or audio message during the week. We calculated the proportion of sent words concentrated in their five highest-volume chats, ranked separately for each participant and week by sent word count. Finally, the proportion of text-message words exchanged in group chats was calculated.

\subsection{Data standardization}
The analysis in this work routinely compares online interaction features, such as message or reaction counts, before and after a pre-specified event. We were interested in relative changes from participants' typical pre-event behavior rather than their absolute activity levels. After weekly aggregation, we transformed each feature using the natural logarithm and standardized the transformed values separately for each participant using their pre-event mean and standard deviation. Unless otherwise indicated (see Robustness analysis), the pre- and post-event periods are specified as 180 days (approximately six months) before and after the invasion date. Each feature is $z$-standardized per participant, providing a common scale for measuring changes relative to the pre-event baseline:

\begin{equation} z_{p,t} = \frac{x_{p,t} - \mu_{p,\mathrm{pre}}}{\sigma_{p,\mathrm{pre}}},\label{eq:individual_z}
 \end{equation}

where $p$ refers to participants, $t$ indexes time unit (weeks), $x_{p,t}$ denotes the log-transformed weekly feature value of participant $p$ on week $t$, and $\mu_{p,\mathrm{pre}}$ and $\sigma_{p,\mathrm{pre}}$ are the mean and standard deviation of the feature over the pre-event period.  For the aggregate analyses, we computed the median of these participant-specific z-scores:

\begin{equation}
Z_t = \operatorname{median}\left\{z_{p,t} : p=1,\ldots,P\right\},
\label{eq:median_z}
\end{equation}

where $P$ is the number of participants and $Z_t$ represents the median standardized activity across participants at week $t$.

\subsection{Interrupted time series analysis}
Interrupted time series (ITS) analysis is typically used to quantify changes in a time-series outcome measured before and after a clearly defined event \cite{Bernal2017}. The event may represent an intervention, such as a public health measure, or an exogenous shock. Unless otherwise indicated, we treat the full-scale Russian invasion of Ukraine on 24 February 2022 as the event and examine whether online interaction activity changed in its aftermath. Figure \ref{fig:methods}B provides an intuitive illustration of the ITS analysis, showing how changes in the activity level ($\beta_2$) and trend ($\beta_3$) are estimated relative to the pre-event trajectory.  

We used a segmented regression interrupted time series model to estimate whether online interactions changed after an event.  Segmentation means that the time series is divided into pre- and post-event windows. The ITS model is then described by the following equation: 

\begin{equation}
Y_t
=
\beta_0
+
\beta_1 t
+
\beta_2 X_t
+
\beta_3 A_t
+
\varepsilon_t,
\label{eq:its}
\end{equation}

where $Y_t$ denotes the standardized activity feature at time point $t$ (in weekly units), $X_t$ is a variable indicating the pre- and post-event periods taking values 0 and 1, respectively.
$A_t$ is the number of weeks elapsed since the event, with $A_t=0$ for all pre-event observations. Hence, the coefficient $\beta_0$ is the baseline level at the beginning of the observation period ($t$=0), while $\beta_1$ is the pre-event temporal trend. The coefficient $\beta_2$ estimates the immediate level change at the event, while $\beta_3$ is the slope change following the event relative to the pre-event trend. The level-change coefficient is expressed in standardized log-feature units, whereas the slope-change coefficient is expressed in these units per week. The post-event slope is \(\beta_1+\beta_3\). 

The model was estimated using ordinary least squares (OLS). While OLS is a standard method for estimating linear regression models \cite{Bernal2017}, conventional OLS assumes that the regression errors are uncorrelated and have constant variance. These assumptions may be violated in time series data because errors for observations close in time may be correlated (serial correlation) and their variance can change over time (heteroskedasticity) \cite{Bottomley2023, Turner2021}. This means that conventional OLS standard errors, and consequently confidence intervals and $p$-values may be inaccurate. To account for these potential violations, we used heteroskedasticity- and autocorrelation-consistent (HAC) Newey-West standard errors \cite{Newey1987}, as recommended by recent papers \cite{Bottomley2023, Turner2021}. This adjusts the estimated standard errors to account for autocorrelation and error variance, while leaving the OLS coefficient estimates unchanged. We defined the maximum lag of autocorrelation following the recommendation by \citet{Bottomley2023}, defined as the integer part of $n^{1/4}$, where $n$ is the number of observations. For the 51 weekly observations in the main analysis, this yielded a maximum lag of two weeks. We report uncorrected 95\% HAC confidence intervals and Bonferroni-adjusted $p$-values, correcting jointly for level- and slope-change tests within each feature family and sample. 

We used two units of analysis for the interrupted time series analysis. First, we conducted ITS at the aggregate level, where the standardized activity of individual participants were combined to obtain a sample-level time series, as defined in Eq.~\ref{eq:median_z}. The resulting coefficients can therefore be interpreted as changes in the overall pattern on activity within the sample. 
Second, we applied the same ITS procedure separately to each participant to account for heterogeneity in individual responses to the event. Each participant's standardized activity (Eq.~\ref{eq:individual_z}) was therefore fitted with an individual segmented regression. This participant-wise analysis allowed us to examine the variation in the magnitude and direction of individual responses as recommended by \citet{Ince2021}.

\subsection{Robustness analysis} \label{sec:robustness}

Although the event date was predefined, similar changes may occur at other points because of natural variation in the time series. We therefore repeated each ITS model using alternative event dates at one-week increments after the actual event, following the multiple design recommendation by \citet{Bernal2017}. All alternative interruption dates fell on Thursdays to match the actual event weekday, resulting in weekly bins of Thursday to Wednesday. We retained the same 180-day pre- and post-event windows, inclusion criteria and model specifications. Specifically, at each alternative date, we checked which participants from the original analysis sample still met the activity requirements during the preceding 180 days. Each participant’s values were then standardized relative to their activity during that period. Finally, percentile ranks were used to compare the  level and slope changes at the actual event with the distribution of estimates obtained for the alternative dates. 

We also repeated the analyses across different pre- and post-event window lengths to assess whether the results depended on the selected 180-day window. Symmetric windows ranged from 60 to 180 days on each side in 10-day increments. Standardization was recalculated using each window’s own pre-event baseline. 

Given the small sample, we took several steps to limit the influence of extreme observations and individual participants. The log transformation compressed large activity values, while median aggregation reduced the influence of participants with extreme standardized values. 

\subsection{Code availability} 
Although the donated data is de-identified and excludes message content, to exclude the theoretical risk of re-identification in such a sensitive context, the original data is not publicly available. The analysis code and simulated data are available in our \href{https://github.com/mbp-lab/dona-wartime-communication-ukraine}{GitHub repository}. Further information about the \href{https://socialonlinedata.com}{Dona platform}, including an interactive demonstration, is also available.. 

\section{Results}
\subsection{Participants and data}

\begin{figure}[h!]
    \centering
    \includegraphics[width=0.5\textwidth,keepaspectratio]{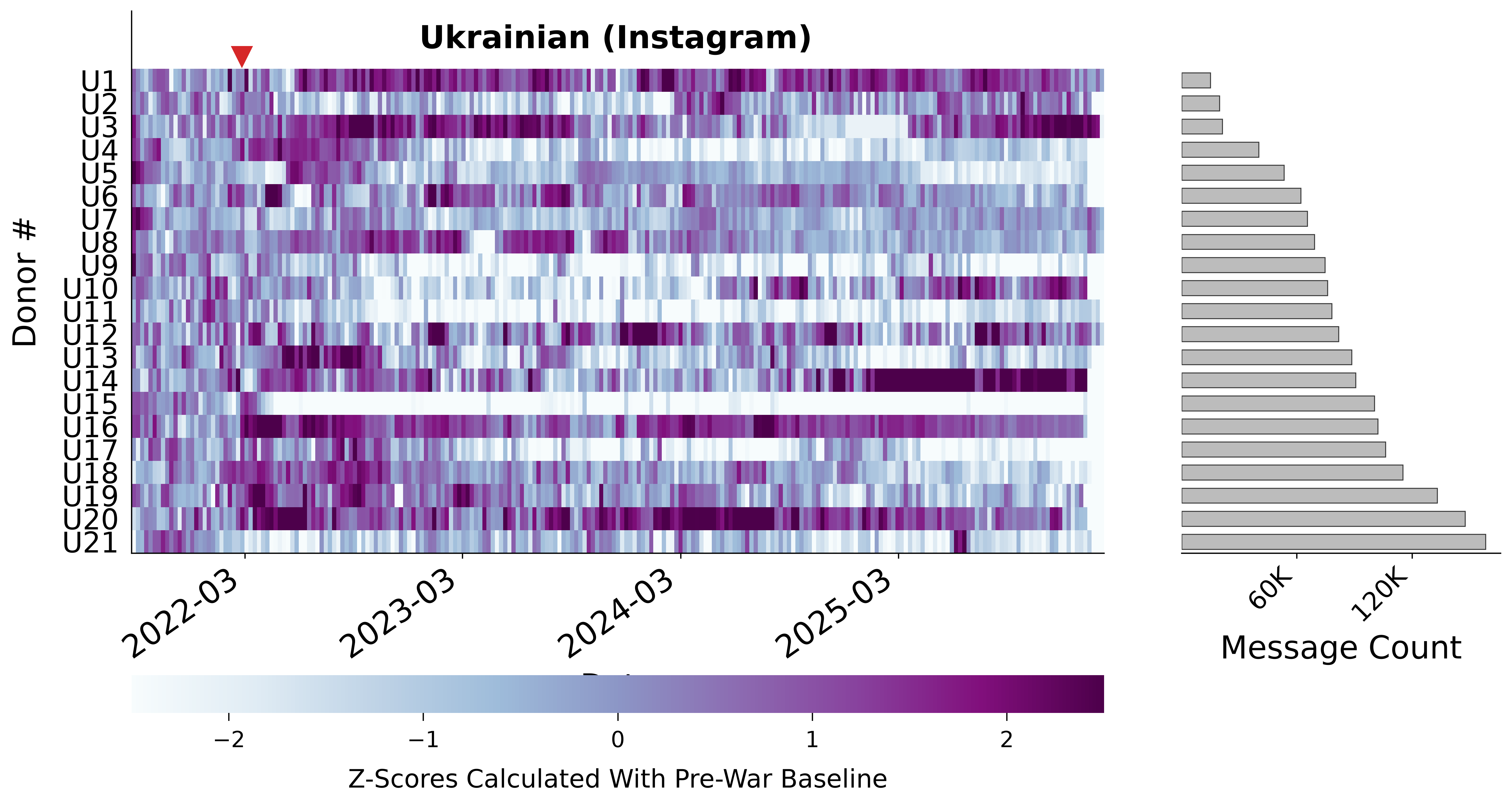}
    \caption{Message counts of Ukrainian participants included in the analysis. The red triangle denotes 24 February 2022, the date of the Russian full-scale invasion in Ukraine. Each cell represents the weekly message count after a log transform, converted to a $z$-score with a participant’s mean and standard deviation in the 180 days before 24 February 2022. The bars on the right show each participant's total text-message count from 28 August 2021 through 3 February 2026.}
    \label{fig:raster-qualifying}
\end{figure}

A total of 24 Ukrainian participants took part in the data collection, and 21 met the inclusion criteria. Their median age was 20 years, and most participants (76.2\%) were female. Only one participant reported being internally displaced within Ukraine. The Instagram donations spanned an average of four and half years. Further details on donation volume and related characteristics are summarized in Table \ref{tab:variables} and Figure \ref{fig:raster-qualifying}.

The German post-hoc analysis group comprised 29 qualifying WhatsApp donations. Twenty-six participants reported their age and gender information, with a median age of 36 years and a 63\% female proportion. Their donations spanned an average of eight and half years. 

\begin{table}[h!]
\centering
\begin{tabular*}{\columnwidth}{
    @{\extracolsep{\fill}}
    p{0.62\columnwidth}
    p{0.30\columnwidth}
}
\toprule
\textbf{Donation characteristic} & \textbf{Value} \\
\midrule
Qualifying donations          & 21 \\
Age of participants (years)   & $20 \pm 1$ \\
Fraction female               & 76.2\% (16/21) \\
Donation span (days)          & $1624.5 \pm 5.8$ \\
Chats per person              & $483 \pm 233$ \\
Text messages                 & $85{,}989 \pm 24{,}591$ \\
Audio messages                & $3{,}386 \pm 2{,}925$ \\
Posts                         & $16 \pm 14$ \\
Reactions                     & $9{,}224 \pm 5{,}872$ \\
Comments                      & $303 \pm 198$ \\
\bottomrule
\end{tabular*}
\caption{Characteristics of qualifying Ukrainian donations. Numerical characteristics are reported as median $\pm$ median absolute deviation (MAD) across the qualifying donations, except where indicated.}
\label{tab:variables}
\end{table}

\subsection{RQ1: Does the intensity of online activity change at invasion onset?}
\begin{figure*}[h!]
    \centering
    \includegraphics[width=0.7\textwidth]{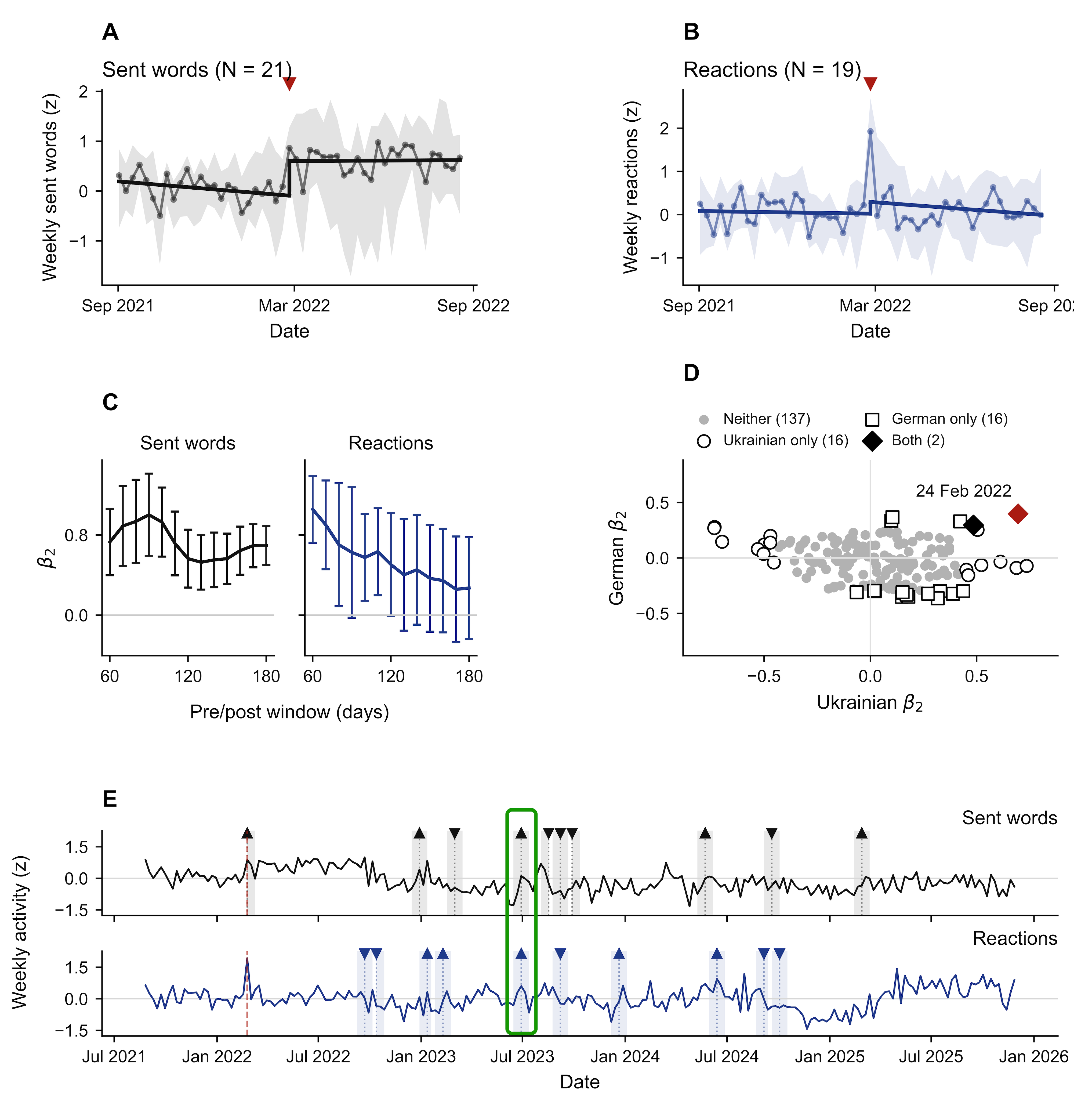}
    \caption{Interaction intensity around the full-scale Russian invasion of Ukraine on 24 February 2022. (A)  Weekly word counts, standardized within participants and aggregated by median across participants. Shaded areas indicate the interquartile range across participants. Solid lines represent the interrupted time-series fits, and red triangles mark the invasion date. (B) Weekly reaction counts, standardized and aggregated as in panel A.  (C) Estimated immediate changes in weekly word and reaction counts across different pre- and post-intervention window lengths around the invasion date. Error bars show HAC-adjusted 95\% confidence intervals. (D) Ukrainian and German level-change estimates obtained using the invasion date and alternative intervention dates. Markers indicate coefficients that exceeded the sample-specific 90th percentile in one of the samples, both or neither. (E) Standardized word and reaction counts for the entire span of available data. The markers indicate the  interruption dates resulting in the five largest $\beta_2$ positive (upward markers) and negative (downward markers) coefficients. Weeks with large coefficients that had a lag of up to four were combined under one marker for visual clarity. Green rectangle shows the dates with the largest positive coefficient for both word counts and reactions.} 
    \label{fig:ITS-main}
\end{figure*}

We first examined whether the invasion was followed by changes in messaging intensity. Figure~\ref{fig:ITS-main}A shows the aggregated word counts of the Ukrainian participants during six months before and after the invasion date. Sent word counts showed an immediate increase ($\beta_2$ = 0.69, 95\% CI  [0.50, 0.89], Bonferroni-adjusted $p<$ 0.001), accompanied by an increase in sent messages ($\beta_2$ = 0.50, 95\% CI  [0.22, 0.79], Bonferroni-adjusted $p$ = 0.006) and average message length ($\beta_2$ = 0.42, 95\% CI [0.18, 0.66], Bonferroni-adjusted $p$ = 0.006). There were no statistically significant changes in the slope of these features. Regarding public communication, reaction counts showed a pronounced spike in the invasion week, followed by a return toward pre-invasion levels (Figure~\ref{fig:ITS-main}B), not reaching statistical significance for neither a level nor a slope change. The share of private activity relative to overall activity also did not show any statistically significant changes. Posts, comments and audio messages were not included in the ITS analysis as separate outcomes because their volume was too low to support reliable estimation. 

\begin{figure*}[h!]
    \centering
    \includegraphics[width=0.7\textwidth]{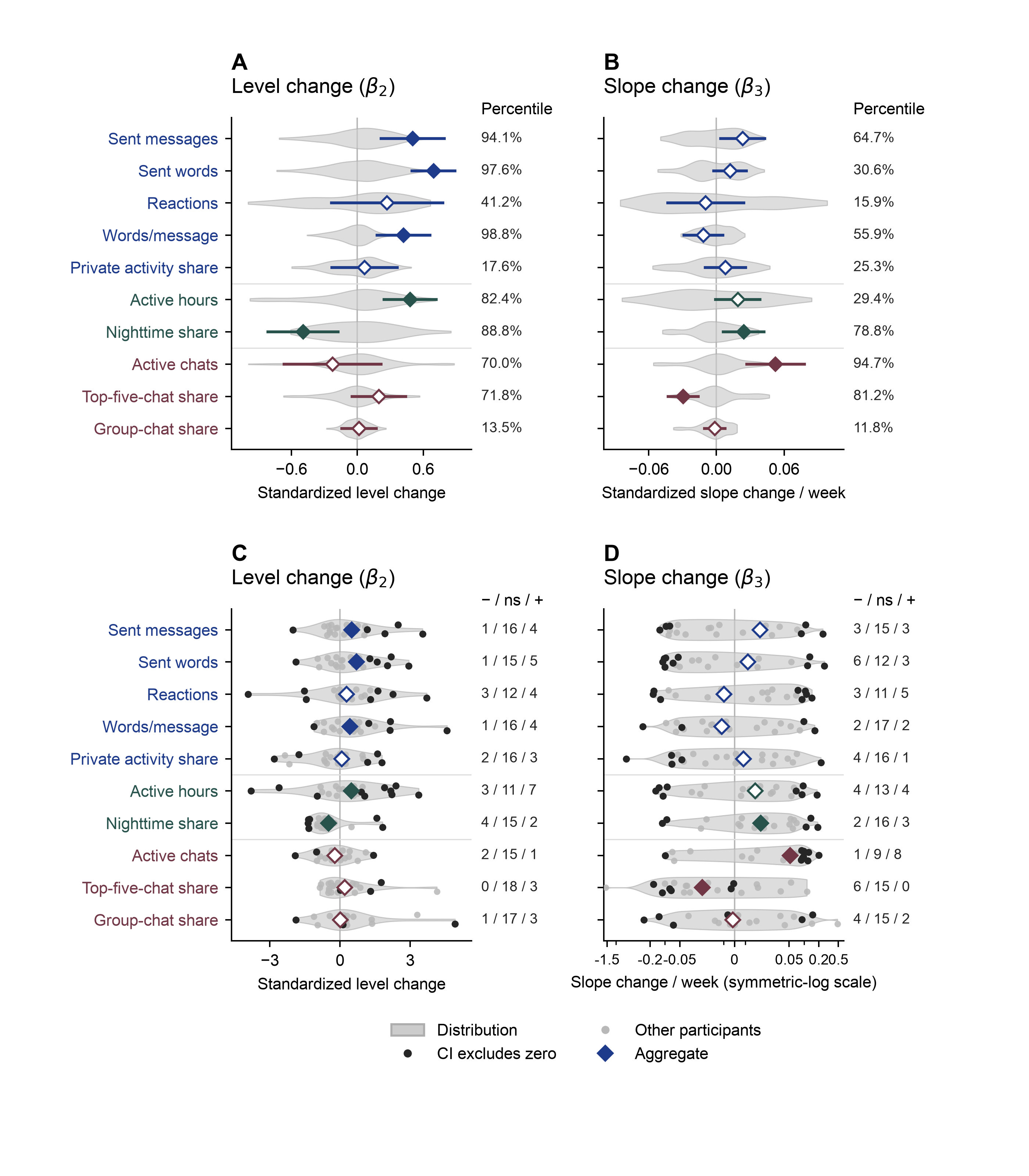}
    \caption{Aggregate and participant-level changes in Ukrainian Instagram activity around the invasion. (A--B) Aggregate immediate level-change ($\beta_2$) and slope-change ($\beta_3$) estimates. Gray distributions show estimates obtained using alternative intervention dates; diamonds mark invasion-date estimates (filled = statistically significant), and horizontal bars show 95\% HAC confidence intervals. Percentiles indicate the proportion of absolute alternative-date coefficients smaller than the absolute invasion-date coefficient. (C--D) Distributions of participant-level invasion-date estimates, with individual participants shown as points and aggregate estimates overlaid as diamonds (filled = significant). Dark points indicate participants for whom the 95\% HAC confidence intervals exclude zero; light points indicate intervals including zero. Counts report negative, non-significant, and positive participant-level changes, respectively.}
    \label{fig:forests}
\end{figure*}

As a robustness check, we varied the pre- and post-intervention windows from 60 to 180 days. The increase in Ukrainian sent word counts remained positive across all examined window lengths, with the 95\% HAC confidence intervals consistently above zero (Figure~\ref{fig:ITS-main}C). Reaction counts also showed positive level-change estimates, but their magnitude generally decreased as the windows widened and the confidence intervals crossed zero for most longer windows. Thus, the word-count increase was robust to window selection, whereas the reaction increase was more sensitive to the observation period. 

Although Russia’s full-scale invasion represents a substantial external shock that was predefined in our analysis, it may not be the only point in the time series leading to communication changes similar to what we observed. Hence, we repeated the analysis with alternative intervention dates at weekly intervals after the invasion date. The coefficient magnitude at the invasion date exceeded the 94th percentile of the coefficient distributions when alternative-date interruptions were included for word count, message count and words per message. For both public (reactions) and private (word and message counts, average message length) communication features, the largest positive ITS level change occurred for the alternative interruption date of 29 June 2023 (Figure~\ref{fig:ITS-main}E, green region).

The post-hoc analysis of the German sample also showed an immediate increase in sent word counts ($\beta_2 = 0.40$, 95\% HAC CI [0.12, 0.67], Bonferroni-adjusted $p = 0.028$). Increases in sent message counts and average message length did not remain statistically significant after Bonferroni correction. The invasion date was one of the only two interruption dates (the other being 3 March 2022) at which both samples showed positive level-change with magnitudes exceeding the 90th percentile of sample-specific coefficient distributions (Figure~\ref{fig:ITS-main}D). Other dates produced relatively large changes in either Ukrainian or German samples, but these did not meet the same criterion simultaneously in both.

Overall, the findings indicate a robust increase in private messaging paired with a brief spike of public activity. Post-hoc analysis with the German sample suggests that increased messaging may have to some extent reached beyond the population directly exposed to the armed conflict.

\subsection{RQ2: Do the structural features of online activity change?}

To examine whether Instagram activity changed beyond overall intensity, we next considered its temporal and network properties (Figure \ref{fig:forests} A--B).
For temporal features, there was an immediate increase in active hours ($\beta_2$ = 0.48, 95\% HAC CI [0.24, 0.72], Bonferroni-adjusted $p < 0.001$), although this change was not particularly unusual relative to the 170 alternative intervention dates (82nd percentile). Nighttime activity share showed an immediate decrease ($\beta_2$ = -0.49, 95\% HAC CI [-0.81, -0.18], Bonferroni-adjusted $p < 0.010$) followed by a positive change in the slope after the invasion ($\beta_3$ = 0.024, 95\% HAC CI [0.006, 0.042], Bonferroni-adjusted $p = 0.036$). Neither the level change nor the slope change estimate was especially unusual relative to alternative dates as their absolute magnitudes fell at the 79th and 89th percentiles, respectively.

Regarding the network properties, there was a significant positive slope change in the number of active chats ($\beta_3$ = 0.052,   95\% CI [0.027, 0.078], Bonferroni-adjusted $p < 0.001$), which was relatively unusual compared with alternative intervention dates (95th percentile). This was accompanied by a significant negative slope change in the share of sent words concentrated in the five most active chats ($\beta_3$ = -0.029, 95\% CI [-0.043, -0.016], Bonferroni-adjusted $p < 0.001$), although it was less unusual relative to the distribution of estimates at alternative intervention dates (81st percentile). There was no statistically significant change in the share of exchanged words in group chats. Together, these patterns are consistent with activity spanning more chats and participants’ sent words becoming less concentrated in their five most active chats. 

The German sample did not show corresponding temporal or network changes, except a positive slope change in nighttime activity share the magnitude of which was not unusual relative to alternative-date estimates. 

\subsection{RQ3: Do inter-personal heterogeneities mask behavioral changes when aggregated?}

To examine heterogeneity that may be obscured by aggregate estimates, we additionally applied the interrupted time series analysis to individual participants' time series (Figure~\ref{fig:forests} C--D). This exploratory analysis used uncorrected 95\% HAC confidence intervals, with detectable change for a participant defined as intervals excluding zero. For most features, the majority of the participant-level coefficients did not meet this criterion. For several features, detectable participant-level changes tend to align with the aggregate direction. One notable example is active chat slope which had confidence intervals entirely above zero for eight participants, consistent with the positive aggregate slope change. Similarly, seven participants exhibited detectable immediate increases in active hours, consistent with the significant positive aggregate level change. The subsequent slope change in active hours, however, revealed a markedly different pattern. Specifically, four participants had confidence intervals above zero and four below zero, while the aggregate slope change was not significant. Other examples are the sent word or reaction counts, for which the aggregate slope estimate was in the opposite direction of where most participants' estimates were, remaining insignificant at the aggregate level (Figure \ref{fig:forests}D). These exploratory participant-level results indicate that aggregate estimates can mask heterogeneous, and in some cases opposing, individual response patterns.

\section{Discussion}
In this study, we analyzed private communication around the onset of Russia's full scale invasion of Ukraine using donated Instagram by a Ukrainian sample. Regarding communication intensity (RQ1), we observed an immediate increase in messaging activity, reflected in the number of sent messages and words. This increase is consistent with previous research showing heightened online activity around major events, such as natural disasters \cite{Fan2020,Ginzarly2025}. Notably, the immediate increase in messaging was not confined to Ukrainian participants but was also detectable in a German sample from an unrelated study. The invasion was among the few examined dates at which both samples showed unusually large increases in messaging, as measured by word counts. For the Ukrainian sample, the largest positive changes in messaging intensity and reactions occurred around 29 June 2023, coinciding with Ukraine’s counteroffensive and the Wagner rebellion against Russia's military leadership. This temporal proximity suggests a possible connection to another major war-related event, although the analysis cannot establish what drove the observed increase.

The immediate increase in private messaging was more robust across observation windows than the change in public reactions, which showed a brief spike around the invasion. This distinction is relevant because much digital trace research on crises relies on publicly observable activity. Our findings suggest that public activity alone may provide an incomplete picture of communication changes around societal shocks, as the detected patterns may depend on the observation window.

Communication changes extended beyond messaging intensity to some of the structural features of online communication (RQ2). Participants exchanged longer messages, showed changes in when they communicated and how their communication was distributed across chats. The clearest departure from usual behavioral variation was an upward shift in the trajectory of weekly active chats. Together with a downward shift in the trajectory of sent-word concentration in the five most active chats, this is consistent with communication becoming more broadly distributed. Nighttime activity share also showed an upward shift in its trajectory, although this was less distinctive relative to changes at other dates.

Our purely quantitative data cannot reveal what psychological or social mechanisms the observed changes represent. They may reflect information exchange, emotional or instrumental support or other forms of interaction that are known to play an important role for community resilience and coping during major societal events \cite{Jurgens2018}. 
Increased online communication paired with slower structural changes, expressed by the slope changes, is also broadly consistent with theories of disaster resilience that distinguish immediate response from longer-term adaptation that take months to years \cite{Townshend2015, Ginzarly2025}. 

Long-term adaptation to adversity may not share the same characteristics across individuals, as people differ in their coping strategies and social interaction patterns. Although our present study was not designed to systematically characterize inter-personal heterogeneity, our participant-level analysis provides preliminary evidence that behavioral responses may differ considerably between individuals (RQ3). Such differences could reflect differences of how people adapt to prolonged disruption. The observed heterogeneity also connects to recent calls to move beyond population-mean inference and consider effects within individuals as an important unit of analysis \cite{Ince2021}. We did not use hierarchical or mixed-effects interrupted time-series models to jointly estimate population- and participant-level changes, as the small sample size limits reliable estimation of more complex random-effects structures. Future work with larger samples could use such approaches to characterize inter-individual heterogeneity more systematically.

While the study benefits from fine-grained longitudinal behavioral data that are typically difficult to access for private communication, it also has  limitations. Our sample is relatively small and limited to young people using Instagram. In addition, the analyzed platforms are likely to capture only parts of participants’ communication networks. Communication through other channels, such as Telegram or Facebook, were not included meaning that the observed patterns should not be interpreted as representing participants’ complete interpersonal communication. We sought to mitigate these limitations through conservative analytical choices, including median-based aggregation, correction for multiple comparisons, confidence interval reporting, robustness analyses and transparent reporting of participant-level heterogeneity.

In terms of analytical approach, communication behavior exhibits substantial temporal dependencies that complicate their modeling. Our alternative-date analysis and reporting of the confidence intervals with HAC correction provided some mitigation. However, future work may incorporate the aspect of temporal autocorrelation more directly into the model beyond the correction of the confidence intervals reported here. Another limitation concerns the fact that all comparable alternative dates occurred after the invasion because sufficient pre-invasion history was unavailable. They therefore represent other points during an ongoing period of war rather than a war-free null period.  While the German sample provided a useful contextual reference and our robustness analyses helped assess how unusual the observed changes were relative to other time points, the absence of a directly comparable control group limits our ability to isolate changes specifically attributable to the invasion. Finally, private communication can be characterized through many additional features and potentially complex, nonlinear relationships between them. Our feature set and segmented time-series models deliberately provide an interpretable characterization of several central dimensions of communication, but cannot capture this full complexity. Future work could derive and test theoretically motivated hypotheses about interaction features, such as reply times \cite{Martin2026}, social signature \cite{Saramaki2014}, interaction balance between dyads \cite{Kovanen2010} or temporal burstiness \cite{Karsai2018}. 

\subsection{Conclusions and future work}
Using privacy-preserving longitudinal data donation, we observed that the onset of the invasion of Ukraine coincided with an immediate increase in private messaging in our Ukrainian sample, accompanied by changes in the trajectory of how communication was distributed across chats and times of day. These findings extend digital trace research on societal crises from public to private communication, while also showing the value of fine-grained longitudinal evidence in  conflict-affected populations. Our findings provide groundwork for several directions for future research on social interactions during societal crises. In particular, network characteristics warrant more detailed examination alongside a broader range of interaction features. The patterns identified here provide a basis for deriving specific hypotheses that can be tested in larger studies. An important next step is to examine whether these patterns generalize to other messaging platforms and more diverse samples. Finally, combining behavioral traces with self-report measures could help relate changes in communication to individuals' perceptions of whether and how social media supports coping with adversity.

\subsection{Acknowledgments}
We thank Florian Martin for his technical support and assistance with troubleshooting during the adaptation of the data donation platform for use in Ukraine. We also thank Benjamin Paassen for facilitating the collaboration between our labs at Bielefeld University and Ukrainian Catholic University. Finally, we thank Alina Deriyeva for her early feedback and for facilitating a discussion of the research topic with Ukrainian students.

\bibliographystyle{unsrtnat}
\bibliography{references}

\end{document}